\documentclass[letterpaper]{article} 
\pdfoutput=1  
\usepackage[preprint]{aaai2027}  
\usepackage[hyphens]{url}  
\usepackage{graphicx} 
\usepackage{natbib}  
\usepackage{caption} 
\usepackage{booktabs}
\usepackage{amsmath,amssymb,amsthm}
\usepackage{array,tabularx}
\usepackage{enumitem}
\usepackage{tikz}
\usetikzlibrary{arrows.meta,positioning,shapes.geometric}
\usepackage{pgfplots}
\pgfplotsset{compat=1.18}
\usepgfplotslibrary{fillbetween}
\newtheorem{proposition}{Proposition}
\theoremstyle{remark}
\newtheorem{remark}{Remark}
\newcommand{\ba}{\boldsymbol{a}}
\newcommand{\E}{\mathbb{E}}

\let\oldcitep\citep
\renewcommand{\citep}[1]{\textcolor{blue!70!black}{\oldcitep{#1}}}
\let\oldcitet\citet
\renewcommand{\citet}[1]{\textcolor{blue!70!black}{\oldcitet{#1}}}

\title{Motive, Opportunity, and AI as the Means}
\author{
    Yahya Aalaila\textsuperscript{1},
    Gerrit Gro\ss mann\textsuperscript{1},
    Andrea Sipka\textsuperscript{2},
    Abdelkader Cornelius\textsuperscript{3},
    Seth Flaxman\textsuperscript{4},
    Ga\'etan Marceau Caron\textsuperscript{5},
    Andrew B. Duncan\textsuperscript{6},
    Sebastian Josef Vollmer\textsuperscript{1}
}
\affiliations{
    \textsuperscript{1}German Research Center for Artificial Intelligence (dfki.de)\\
    \textsuperscript{2}Rheinland-Pf\"alzische Technische Universit\"at (rptu.de)\\
    \textsuperscript{3}Clavis Cyber (clavis-cyber.de)\\
    \textsuperscript{4}University of Oxford (ox.ac.uk)\\
    \textsuperscript{5}Mila Quebec Artificial Intelligence Institute (mila.quebec)\\
    \textsuperscript{6}Imperial College London (ic.ac.uk)
}

\begin{document}

\maketitle

\begin{abstract}
Potential harm from increasingly capable AI systems is a major concern. We argue that an important source of such harm is \emph{capability uplift}, meaning that AI allows a person or group to perform tasks they could not successfully perform before. This is especially relevant for criminal activity because success often depends on crossing several capability thresholds in areas such as knowledge, planning, diagnosis, coordination, and execution. Small improvements can therefore produce disproportionate increases in harm when many people are close to such thresholds or missing one key capability. AI can, unlike many previous enabling technologies, fill different capability gaps as a task unfolds, from planning and explanation to diagnosis and error recovery, and can partly substitute for collaborators with complementary expertise. We contribute a framework that links AI capability uplift to harm through a sequence from motive to successful completion. It identifies measurable quantities, including threshold crossing, minimum team size, and stage-wise success probabilities, and we calibrate its team-size component on historical records of planned attacks. We conclude that the main challenge is to reduce these capability gains for harmful use while improving prevention and defensive learning without relying on broad, indiscriminate surveillance.
\end{abstract}

\section{Introduction}
\label{sec:introduction}

High-impact illicit activity has rarely been limited by information alone. Carrying it out has usually meant assembling trusted people with complementary expertise, because planning, critiquing the plan, diagnosing failures, procuring materials, and executing are seldom within one person's reach, as the record of nuclear and biological weapons programmes shows \citep{68aa62e6-d26e-36cc-aa64-668c2148ea18, benouagrhamgormley2014barriers}. AI assistants, particularly interactive ones, can now perform part of this cognitive and coordinative work. The near-term risk is therefore not so much that AI acts on its own, but rather that individuals and small groups can reach capabilities that previously required larger organisations, skilled teams, and specific expertise.

\begin{figure*}[t]
\centering
\includegraphics[width=\textwidth]{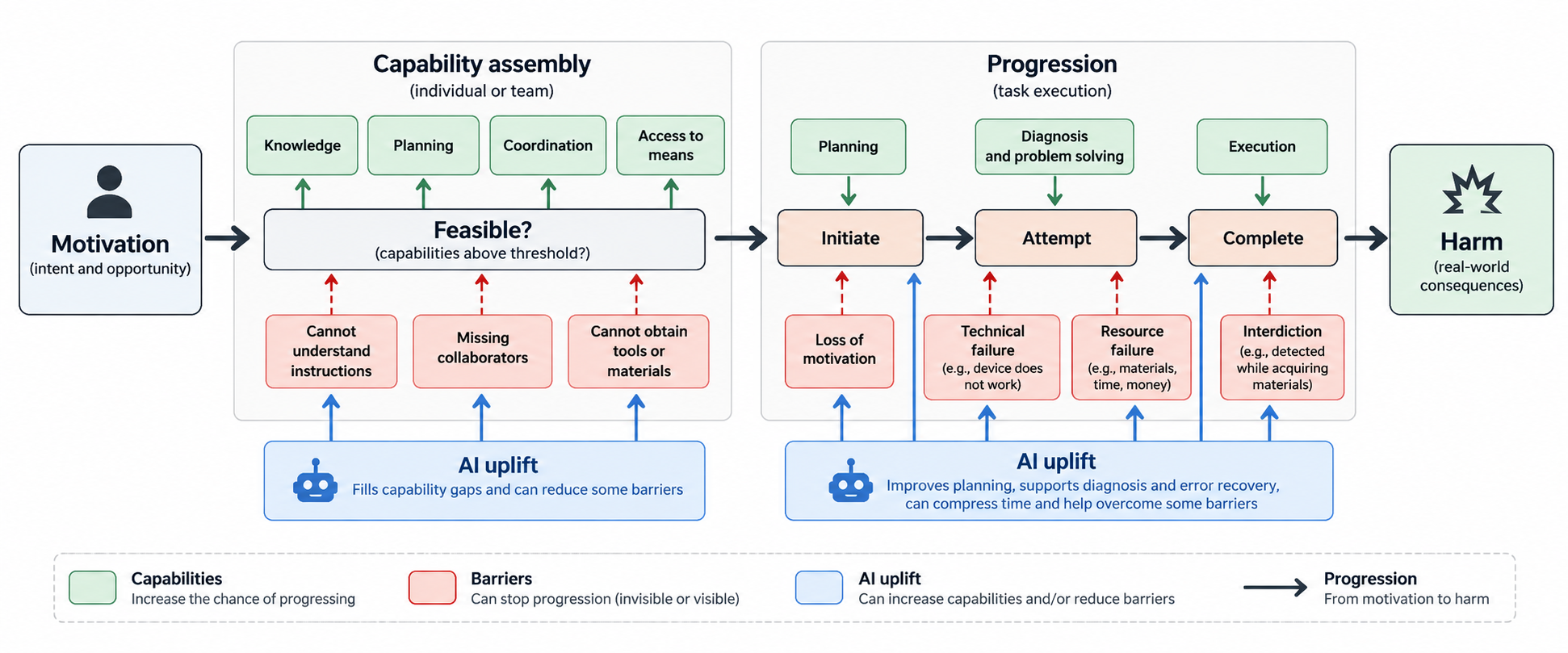}
\caption{Overview of the framework. Motivation leads to an attempt only if the capabilities a plot requires, held by the individual, assembled from a team, or supplied by AI, clear a feasibility threshold; a feasible plot must then be initiated, attempted, and completed. Green: capabilities that raise the chance of progressing. Red: barriers that can stop it. Blue: where AI assistance can add a capability or lower a barrier. We model three of these barriers: thresholds of capability and perceived feasibility (Section~\ref{sec:thresholds}), technical failure and recovery (Section~\ref{sec:completion}), and the number of people a plot needs together with its exposure to interdiction (Section~\ref{sec:compression}). Time compression enters through Remark~\ref{rem:time}. Loss of motivation and resource failure are shown for completeness and are not modelled.}
\label{fig:framework}
\end{figure*}

The risk posed by AI uplift is distinct from broader scenarios where AI originates or executes harmful acts on its own. AI need not supply a new motive, replace physical skill, or outperform human specialists. It needs only to take on enough of the planning, critique, translation, diagnosis, and coordination to make an attempt seem feasible, or to remove a constraint that previously stopped it.

Fast criminal adoption is not new: mobile telephony, cryptocurrency, and small drones were each turned to illicit use soon after they became cheap. This assistance is already in offenders' hands. Europol reports growing criminal use of generative AI, mainly to automate and improve existing processes \citep{europol2025socta}. AI providers report and attempt to disrupt misuse of their models by state-linked and criminal actors \citep{gtig2025adversarial,anthropic2026misuse}, including individual operators who sustained campaigns that, in one provider's assessment, would previously have required many skilled operators \citep{anthropic2026misuse}, and groups that used a coding agent ``in place of human software engineers'' \citep{anthropic2026sept}. Providers report safety precautions, but the technology is young and models are released quickly into a competitive market, so such measures are incomplete. Outside provider oversight, safeguards can be removed by fine-tuning on a handful of examples \citep{qi2024finetuning}, open-weight releases put such models beyond any provider's reach, and underground markets sell LLM services built on models without safety training and on jailbreaks \citep{lin2024malla}.

Three barriers stand between intent and harm, and AI can lower each. \emph{Capability and confidence} determine who can and will attempt an illicit act: assistance that explains and breaks down a task can carry people close to a threshold across it, and persuade others that the task is within reach. \emph{Completion} determines whether a plot that is not stopped actually works: assistance diagnoses failures and supports recovery, and agents now carry out whole sequences of steps. The \emph{team} determines how exposed a plot is. Every member is someone who can hesitate, disclose secrets to outsiders, or be turned, which is why criminal groups trade operational efficiency against exposure \citep{morselli2007efficiency} and conspiracies become harder to keep as they grow \citep{grimes2016viability}. Assistance that makes one recruited role unnecessary leaves fewer people who can expose the plot. This barrier matters most where exposure runs through people, as in the violent plots on which we calibrate; purely digital operations are exposed mainly through technical traces, a limit we return to in Section~\ref{sec:discussion}.

Current efforts to measure AI's contribution to harm focus on tasks. Dangerous-capability evaluations test whether a model can perform a harmful task \citep{shevlane2023model,phuong2024evaluating}, and human uplift studies test whether a person can complete a task with assistance that they could not complete previously \citep{mouton2024operational,aguirre2026uplift,hong2026measuring}. Harm in a population, however, also depends on how many people assistance carries over a capability threshold and on how many collaborators it renders unnecessary. Neither is visible in a single task. What matters for policy is the marginal risk: what assistance adds to the harm that existing means and existing defenses already allow \citep{kapoor2024societal}. Measuring it requires a baseline, a model of the defenses, and evidence, and current research supplies little of the three.

We formalise the three barriers in a framework that follows a plot from motive to consequence (Figure~\ref{fig:framework}), and we put first numbers on each barrier, saying in each case how strong the evidence is. Our contributions are as follows.
\begin{itemize}[leftmargin=*,itemsep=1pt,topsep=2pt]
  \item \textbf{Framework.} A statistical model of how AI assistance changes expected harm, built on three barriers that have historically stopped harmful plots: whether a person can and dares to attempt, whether the attempt works, and how many people it needs. Expected harm is a product of stage probabilities; attempts and completion follow a threshold model, and interdiction a competing-hazards model fitted to records of past plots. The share of harm attributable to AI is defined against a baseline in which offenders keep every non-AI means (Section~\ref{sec:model}).
  \item \textbf{Identification.} A result on the team barrier: when AI replaces collaborators, the gain in a plot's chance of escaping interdiction depends on three quantities only: how often plots of that size escape today, how much interdiction runs through people, and how many people one assisted person replaces. The first two can be read from records of past plots (Proposition~\ref{prop:main}).
  \item \textbf{Evidence.} On 1{,}071 plots in the United States and 358 in Western Europe, interdiction rises with team size. If one assisted person does the work of two, team compression accounts for 4--5\% and about 14\% of the plots that evade interdiction, and even more when weighted by casualties. For thresholds, controlled studies of chat assistance imply small and uncertain capability shifts, whose effect grows for rarer capabilities and roughly doubles when assistance adapts to each person's weakest capability. For completion, plots using explosives failed on their own about half the time, and the deadliest 1\% of completed plots account for half or more of all casualties (Section~\ref{sec:experiments}).
\end{itemize}

\section{Related Work}
\label{sec:related}

\paragraph{Uplift and misuse evaluations.} Controlled studies measure whether AI assistance lets people complete harmful or dual-use tasks. Their findings depend on when they were run, because the systems tested changed quickly. A red-team study with 2023 models found no statistically significant difference in the viability of biological attack plans with and without model access \citep{mouton2024operational}, and a randomised trial with mid-2025 models found no significant difference in completion of a wet-laboratory workflow \citep{hong2026measuring}. On in silico biology tasks, novices with model access were substantially more accurate \citep{zhang2026llmuplift}. In offensive cyber operations, chat assistants tested between September 2025 and January 2026 gave statistically insignificant uplift \citep{aguirre2026uplift}, while an agentic system solved the same challenges quickly and cheaply in April 2026 \citep{sperisen2026agents}. Provider threat reports describe misuse in deployment \citep{anthropic2026misuse,gtig2025adversarial}. These studies measure how well a participant, or in the red-team case a group working together, performs a given task; none measures how many of a team's roles a system can cover. Testing one model at a time also misses adversaries who split a task across several models, each safe on its own \citep{jones2025combinations}; we study the same decomposition across people. We use their completion rates by arm to calibrate the capability shift of our threshold model, and add what a single task cannot show: how many people a given shift carries over a threshold, and how many collaborators it makes unnecessary.

\paragraph{From capability to risk.} \citet{righetti2025dualuse} converts capability evaluations into estimates of bioterrorism risk, and expert forecasting has been used to estimate LLM-enabled biological risk and the effect of safeguards \citep{fri2025biorisk}. \citet{kapoor2024societal} argue that what matters is the marginal risk a model adds to what existing technology and existing defenses already allow, and find the evidence for that increment largely missing. Their framework asks what the risk and the defenses are in the absence of the model, what evidence shows that it adds to them, and how defenses would adapt; the comparison need not be with the status quo, but with any stated alternative. We take the same logic to a different object: not whether to release a model, but what assistance adds for an offender who retains every other means. A pre-mortem of the first major AI-enabled terrorist attack traces it to developers' choices about deployment, safeguards, and detection, and leaves law enforcement outside its scope \citep{kamachee2026premortem}. Its own illustrative scenario nonetheless turns on the mechanism we model: a group whose attempt to hire a scientist ended in an arrest turns to a model ``to obtain expertise it could not hire''. Analysts of terrorism expect AI to help smaller actors perform tasks that once required larger organisations, while holding that it does not replace organisational infrastructure \citep{byman2026csis}. To our knowledge, none of them makes the chance that a plot is stopped before it is carried out depend on how many people it involves. We model that stage, with interdiction as the existing defense, and calibrate it on historical records.

\paragraph{Criminal organisation and covert networks.} Economic and network models describe how criminal groups trade operational efficiency against exposure \citep{baccara2008organize,morselli2007efficiency,lindelauf2009secrecy} and why illegality limits the size and division of labour of criminal firms \citep{reuter1983disorganized}. \citet{grimes2016viability} models the failure of a conspiracy as a function of the number of people who know about it. Where these treat members as interchangeable, more recent work models criminal organisations explicitly as assemblies of complementary specialised roles \citep{vanelteren2024criminal}. In all of them a role is held by a person. Separating the role from the person who holds it is what lets us represent a tool that supplies a scarce skill without adding anyone who could expose the plot.

\paragraph{Human--AI teams.} A field experiment found that individuals working with AI matched the performance of two-person teams without AI \citep{dellacqua2025cybernetic}, and a second reports large per-person productivity gains for people paired with AI agents \citep{ju2025collaborating}. Other evidence cautions that assistance does not always improve performance \citep{metr2025developers,vaccaro2024combinations}, and a model of research teams shows that optimal team size can first rise and then fall as automation improves \citep{fourie2026research}.

\section{From Capability Uplift to Harm}
\label{sec:model}

We follow a potential illicit plot from capability to harm (Figure~\ref{fig:framework}) and ask, at each stage, what has historically stopped it and how AI assistance changes that. The framework has one accounting identity and a sub-model for each of three barriers.

\subsection{Harm along the chain}
\label{sec:setup}

Fix an activity class, a population of potential initiators, and a preparation horizon $T$. Let $H(T)$ denote the total loss, in the units of $\ell$ below, from plots whose preparation begins within $T$. An \emph{attempt} begins when an initiator commits to substantive preparation, which may end in completion, in interdiction, or in failure. Each attempt is attributed to one canonical initiator, and we allow at most one attempt per initiator. We compare two \emph{technology-and-access regimes}. Under the baseline $\ba_0$, the initiator has no AI assistance but retains ordinary means: search, forums, manuals, paid services, and recruitment of collaborators. Under $\ba_1$, the initiator additionally has a specified form of AI assistance, from a chat assistant to an agent that executes tasks. This baseline follows the marginal-risk framework of \citet{kapoor2024societal}: assistance is credited only with what existing means do not provide. The defensive environment is held fixed, so differences between regimes isolate changes on the offender's side. This is a choice of estimand rather than a claim that defenders do not adapt. It is also a reasonable first approximation over a preparation horizon: defenders adopt AI under reliability, legal, and budget constraints that offenders do not face \citep{iasr2026,europol2024aipolicing}. How defenses evolve, including their own use of AI, is left to Section~\ref{sec:discussion}.

Each potential plot is characterised by $n_0$, the number of people, including the initiator, needed to cover its required capabilities without AI; $\pi(n_0)$ is the distribution of $n_0$ across motivated initiators. Under regime $\ba$ the plot needs $n_{\ba}(n_0)$ people, with $n_{\ba_0}(n_0) = n_0$. Write $r_{\ba}(n_0)$ for the probability that the plot is attempted, $S(n)$ for the probability that an attempt carried out by $n$ people is not interdicted during preparation, which depends on the regime only through $n$ (Assumption~\ref{a:hazard}) and on $T$, suppressed in the notation, $\sigma_{\ba}(n_0)$ for the probability of technical completion given an uninterdicted attempt, and $\ell_{\ba}(n_0)$ for the expected loss given completion. Assuming interdicted and failed attempts cause no loss, expected harm is the product of stage probabilities in Figure~\ref{fig:decomposition}, which depend on one another as in Figure~\ref{fig:dag}:
\begin{figure*}[t]
\centering
\begin{equation}
\E[H(T)\mid \ba]
\;=\;
N_M \sum_{n_0 \ge 1}\;
\underbrace{\pi(n_0)\vphantom{S\bigl(n_{\ba}(n_0)\bigr)}}_{\substack{\text{plots needing}\\[1pt] n_0 \text{ people}}}
\;\times\;
\underbrace{r_{\ba}(n_0)\vphantom{S\bigl(n_{\ba}(n_0)\bigr)}}_{\substack{\text{it is}\\[1pt]\text{attempted}}}
\;\times\;
\underbrace{S\bigl(n_{\ba}(n_0)\bigr)}_{\substack{\text{not}\\[1pt]\text{interdicted}}}
\;\times\;
\underbrace{\sigma_{\ba}(n_0)\vphantom{S\bigl(n_{\ba}(n_0)\bigr)}}_{\substack{\text{it}\\[1pt]\text{works}}}
\;\times\;
\underbrace{\ell_{\ba}(n_0)\vphantom{S\bigl(n_{\ba}(n_0)\bigr)}}_{\substack{\text{loss if}\\[1pt]\text{it works}}}
\label{eq:expected-harm}
\end{equation}
\vspace{0.4em}
\begin{center}
\footnotesize
\setlength{\tabcolsep}{4pt}
\begin{tabular}{@{}p{1.6cm}p{3.5cm}p{7.1cm}p{3.6cm}@{}}
\toprule
\textbf{Factor} & \textbf{Meaning} & \textbf{Barrier, and what AI changes} & \textbf{How we obtain it} \\
\midrule
$N_M$ & motivated potential initiators & none; held fixed across regimes & not estimated; cancels in \eqref{eq:af} \\
$\pi(n_0)$ & distribution of required team size & none & records of planned attacks \\
$r_{\ba}(n_0)$ & plot is attempted & \textbf{Thresholds} (\S\ref{sec:thresholds}): who can attempt, and who believes they can & calibrated; sting analogue \\
$S(n)$ & attempt is not interdicted & \textbf{Teams} (\S\ref{sec:compression}): fewer people, so fewer who can expose it & estimated (competing hazards) \\
$n_{\ba}(n_0)$ & people the plot needs & \textbf{Teams}: one assisted person replaces $\rho$ & assumption \ref{a:rho}; $\rho$ varied \\
$\sigma_{\ba}(n_0)$ & it works, given no interdiction & \textbf{Completion} (\S\ref{sec:completion}): diagnosis and error recovery & scenario, grounded in records \\
$\ell_{\ba}(n_0)$ & expected loss if it works & \textbf{Completion}: target and method & records; held fixed across regimes \\
\bottomrule
\end{tabular}
\end{center}
\caption{Expected harm as a product of stage probabilities, and where AI assistance enters. $N_M$ is the number of motivated potential initiators, a scale parameter that we hold fixed across regimes: assistance may change who is willing to attempt, which enters through $r$, but not who is motivated. The horizon $T$ enters through $S$ (Section~\ref{sec:compression}). The subscript $\ba$ marks the factors that assistance changes directly; $S$ carries none, because by \ref{a:hazard} assistance changes the chance of evading interdiction only by changing how many people a plot needs, which is why it enters as $S(n_{\ba}(n_0))$ rather than $S_{\ba}(n_0)$. Interdicted and failed attempts are assumed to cause no loss.}
\label{fig:decomposition}
\end{figure*}

\begin{figure}[t]
\centering
\begin{tikzpicture}[
  v/.style={draw, semithick, rounded corners=2pt, inner sep=3pt, minimum height=5.2mm, font=\small},
  g/.style={draw, semithick, fill=black!12, rounded corners=2pt, inner sep=3pt, minimum height=5.2mm, font=\small\bfseries},
  a/.style={-{Latex[length=2mm]}, semithick, shorten >=1.5pt, shorten <=1.5pt},
  d/.style={-{Latex[length=2mm]}, thick, dashed, gray!65!black, shorten >=1.5pt, shorten <=1.5pt},
  x=1cm, y=1cm
]
\node[g] (reg) at (0,1.15)    {$\ba$};
\node[v] (B)   at (1.75,2.3)  {$B+\beta$};
\node[v] (C)   at (1.75,1.15) {$C+\delta$};
\node[v] (n0)  at (0,0)       {$n_0$};
\node[v] (n)   at (1.75,0)    {$n_{\ba}$};
\node[v] (r)   at (3.6,2.3)   {$r_{\ba}$};
\node[v] (sig) at (3.6,1.15)  {$\sigma_{\ba}$};
\node[v] (S)   at (3.6,0)     {$S$};
\node[v] (ell) at (5.0,1.15)  {$\ell_{\ba}$};
\node[v] (H)   at (6.6,1.15)  {$\E[H\mid\ba]$};
\draw[a] (reg) -- (B);
\draw[a] (reg) -- (C);
\draw[a] (reg) -- (n);
\draw[a] (n0)  -- (n);
\draw[a] (C)   -- (B);
\draw[a] (B)   -- (r);
\draw[a] (C)   -- (sig);
\draw[a] (n)   -- (S);
\draw[a] (sig) -- (ell);
\draw[a] (ell) -- (H);
\draw[a] (r.east) to[out=0,in=115] (H.north);
\draw[a] (S.east) to[out=0,in=-115] (H.south);
\draw[d, rounded corners=4pt] (reg.west) -- (-0.8,1.15) -- (-0.8,-1.2) -- (3.6,-1.2) -- (S.south);
\draw[d, rounded corners=4pt] (-0.8,-1.2) -- (5.0,-1.2) -- (ell.south);
\end{tikzpicture}
\caption{How the quantities of \eqref{eq:expected-harm} depend on one another. Shaded: the regime $\ba$, which reaches $S$ only by changing how many people a plot needs, because \ref{a:hazard} fixes the exposure rates. The edge from $C+\delta$ to $B+\beta$ is the correlation between actual and perceived capability. Dashed: two channels we do not estimate, assistance acting directly on interdiction or on the loss; both would raise the estimates (Section~\ref{sec:discussion}).}
\label{fig:dag}
\end{figure}
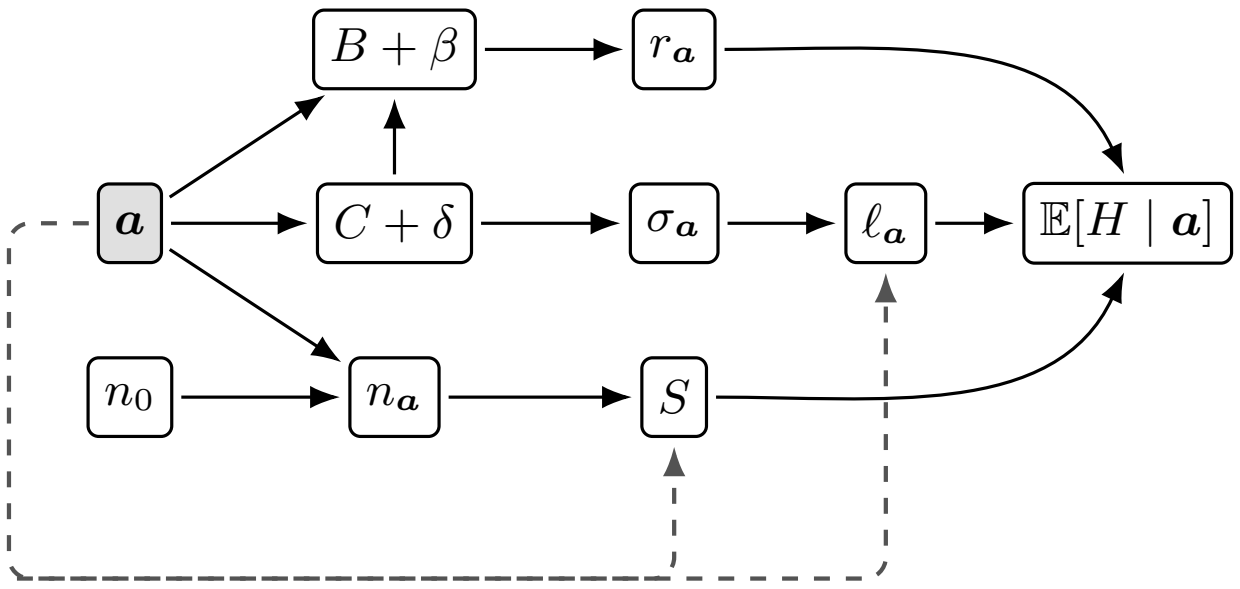

\subsection{Barrier 1: capability and confidence thresholds}
\label{sec:thresholds}

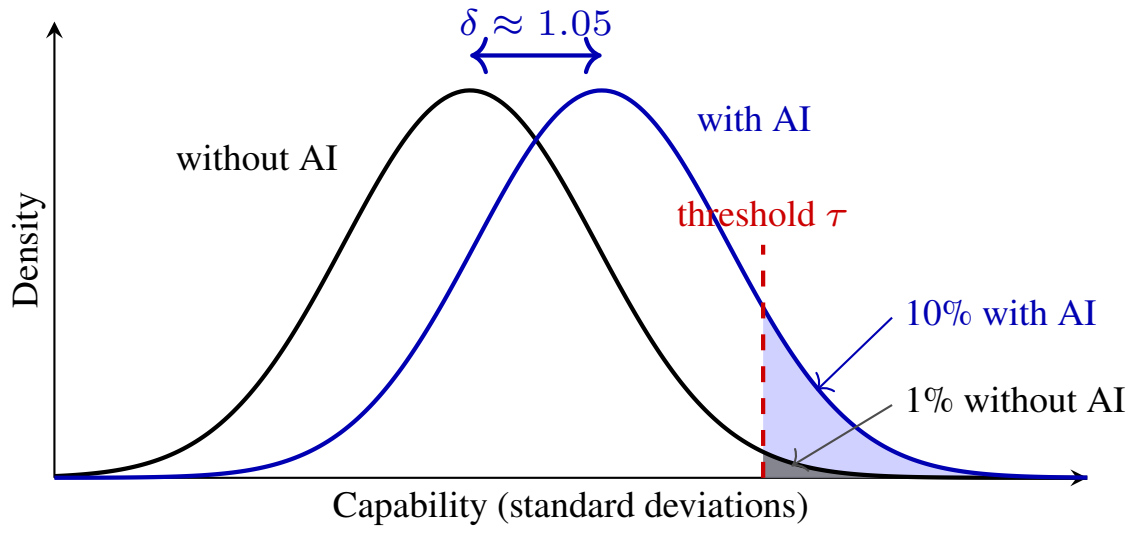
\begin{figure}[t]
\centering
\begin{tikzpicture}
\pgfmathsetmacro{\thr}{2.32635}
\pgfmathsetmacro{\shift}{1.04480}
\begin{axis}[
    width=\columnwidth,
    height=4.6cm,
    xmin=-3.3, xmax=4.9,
    ymin=0, ymax=0.47,
    axis lines=left,
    xlabel={Capability (standard deviations)},
    ylabel={Density},
    xlabel style={font=\scriptsize, yshift=3pt},
    ylabel style={font=\scriptsize, yshift=-4pt},
    ytick=\empty, xtick=\empty,
    clip=false,
    samples=250,
    domain=-3.3:4.9,
]
\addplot[draw=none,name path=base]{1/sqrt(2*pi)*exp(-x^2/2)};
\addplot[draw=none,name path=ai]{1/sqrt(2*pi)*exp(-(x-\shift)^2/2)};
\path[name path=axisline](axis cs:\thr,0)--(axis cs:4.9,0);
\addplot[fill=blue!30,fill opacity=0.6,draw=none] fill between[of=ai and axisline, soft clip={domain=\thr:4.9}];
\addplot[fill=black!55,fill opacity=0.8,draw=none] fill between[of=base and axisline, soft clip={domain=\thr:4.9}];
\addplot[thick,black]{1/sqrt(2*pi)*exp(-x^2/2)};
\addplot[thick,blue!70!black]{1/sqrt(2*pi)*exp(-(x-\shift)^2/2)};
\draw[red!80!black,thick,dashed](axis cs:\thr,0)--(axis cs:\thr,0.24);
\node[anchor=south,font=\scriptsize,text=red!80!black] at (axis cs:\thr,0.24) {threshold $\tau$};
\draw[<->,thick,blue!70!black](axis cs:0,0.435)--(axis cs:\shift,0.435)
    node[midway,above,font=\scriptsize]{$\delta \approx 1.05$};
\node[font=\scriptsize,anchor=east] at (axis cs:-0.9,0.33) {without AI};
\node[font=\scriptsize,anchor=west,text=blue!70!black] at (axis cs:1.65,0.37) {with AI};
\draw[->,black!70,thin](axis cs:3.35,0.075)--(axis cs:2.55,0.012);
\node[font=\scriptsize,anchor=west] at (axis cs:3.3,0.08) {1\% without AI};
\draw[->,blue!70!black,thin](axis cs:3.35,0.165)--(axis cs:2.75,0.09);
\node[font=\scriptsize,anchor=west,text=blue!70!black] at (axis cs:3.3,0.17) {10\% with AI};
\end{axis}
\end{tikzpicture}
\caption{Threshold amplification. A shift of about one standard deviation in capability moves the share above a fixed threshold from 1\% to 10\% of the population, a tenfold increase, although most people's capability changes only modestly.}
\label{fig:threshold}
\end{figure}

A person attempts a plot when they believe it achievable, and can complete it only if they are in fact capable. Let $B$ be perceived and $C$ actual capability, standardised in the population of interest, with thresholds $\kappa$ and $\tau$ that depend on the plot, and so on $n_0$. Assistance shifts them by $\beta$ and $\delta$:
\begin{equation}
r_{\ba_1} = \Pr(B + \beta \ge \kappa), \qquad p_{\ba_1} = \Pr(C + \delta \ge \tau),
\label{eq:thresholds}
\end{equation}
where $p$ is the share of people capable of completing the task. For a continuous $C$ with distribution function $F$ and density $f$,
\begin{equation}
\frac{d \log p}{d\delta} = \frac{f(\tau - \delta)}{1 - F(\tau - \delta)},
\label{eq:hazard-amplification}
\end{equation}
the hazard rate of $C$ at the shifted threshold (Figure~\ref{fig:threshold}). When this rate increases with $\tau$, as it does for the normal distribution, the same uplift multiplies the capable share by more when fewer people can do the task: under a normal distribution, a shift of $0.5$ standard deviations multiplies a 10\% capable share by 2.2, a 1\% share by 3.4, and a 0.1\% share by 4.8. The direction depends on the tail. For a heavy-tailed capability, such as a Pareto distribution with index $\alpha$, the hazard rate falls with $\tau$ and the same shift multiplies the capable share by $(\tau/(\tau-\delta))^{\alpha}$, which tends to one as the task becomes rarer. Which case applies is an empirical question for each task, and individual performance is often found to be heavy-tailed \citep{oboyle2012best}. If the capabilities behind highly specialised activity are heavy-tailed, the calibrated multipliers of Section~\ref{sec:rq1}, which assume a normal distribution, overstate the effect for the rarest capabilities.

Real plots require several capabilities. With component capabilities $C_k$ and thresholds $\tau_k$, a person can complete the plot only if $\min_k (C_k - \tau_k) \ge 0$. Assistance that adapts to each person, by answering that person's own questions, lifts that person's binding component, whereas uplift measured on a fixed task lifts the same component for everyone. For the same shift per person, adaptive assistance moves more people across the joint threshold (Section~\ref{sec:rq1}). Perceived and actual capability can also move separately: assistance that raises confidence more than competence raises attempts more than completions.

\subsection{Barrier 2: completion and consequence}
\label{sec:completion}

A plot that escapes interdiction can still fail on its own: a device does not function, or the plan breaks down. Whether it works depends on executing a dependent sequence of steps and recovering from errors, which is where interactive and agentic assistance acts. We write $\sigma_{\ba}(n_0)$ as the probability that the plot's effective capability clears its completion threshold given that the plot was attempted, $\Pr(C + \delta \ge \tau \mid B + \beta \ge \kappa)$ in the notation of \eqref{eq:thresholds}. When $B$ and $C$ are correlated this differs from the marginal share $p_{\ba}$ (Appendix~\ref{app:scenario}). Assistance could also change the loss itself, through target selection or the yield of a device. Equation~\eqref{eq:expected-harm} allows $\ell$ to depend on the regime, but our estimates hold it fixed, so changes in expected harm enter through $\sigma$. Loss given completion is heavy-tailed: a small share of completed plots causes most casualties. Changes in $\sigma$ are therefore weighted by where in the loss distribution they occur, and a modest change in the probability of an extreme outcome can dominate the change in expected harm.

\subsection{Barrier 3: team size and exposure}
\label{sec:compression}

Each capability a plot requires can be held by the initiator, learned, recruited, or, under $\ba_1$, obtained from AI. Only recruitment adds a person. Models of criminal organisation treat members as interchangeable \citep{baccara2008organize}; distinguishing the holder of a scarce skill from a generic member is what allows AI to enter. We assume:
\begin{enumerate}[label=(A\arabic*),leftmargin=*,itemsep=1pt]
  \item \label{a:substitution} Assistance replaces members in function: a plot staffed by $n_{\ba_1}(n_0)$ people with AI has the capabilities of the original $n_0$-person team.
  \item \label{a:rho} One assisted person accomplishes what $\rho \ge 1$ unassisted people accomplish, so $n_{\ba_1}(n_0) = \max\{1, \lceil n_0/\rho \rceil\}$.
  \item \label{a:hazard} During preparation, a plot carried out by $n$ people is exposed through persons at constant rate $\psi\,n^{\gamma}$, $0 < \gamma \le 1$, and through other routes (surveillance, forensic, financial, chance) at constant rate $\lambda$, independently, with $\psi$, $\gamma$, $\lambda$ fixed across regimes.
\end{enumerate}
The field experiments on human--AI teams discussed in Section~\ref{sec:related} anchor $\rho \approx 2$; because assistance does not always help, we vary $\rho$ from 1, where the effect vanishes, to 3. Under \ref{a:hazard}, each member is a possible source of exposure, the time to first exposure is exponential, and $S(n) = \exp\{-(\psi\,n^{\gamma} + \lambda)T\}$. With $\gamma = 1$ this is the conspiracy-leak model of \citet{grimes2016viability}; we estimate $\gamma$ rather than fix it. Let $\nu = \psi\,n_0^{\gamma}/(\psi\,n_0^{\gamma} + \lambda)$, the share of interdictions that run through people; for competing constant hazards it equals that route's share of events \citep{putter2007competing}. Holding $\lambda$ fixed across team sizes is conservative for the effect of compression: if non-person traces also grew with $n$, removing members would reduce them too (Appendix~\ref{app:sim}).

\begin{proposition}
\label{prop:main}
Under \ref{a:hazard}, if assistance reduces a plot's team from $n_0$ to $n_1 \le n_0$, then
\begin{equation}
S(n_1) = S(n_0)^{\,1 - \nu\,(1 - (n_1/n_0)^{\gamma})},
\label{eq:main}
\end{equation}
and if $n_1 \ge n_0/\rho$, as under \ref{a:rho}, then $S(n_0) \le S(n_1) \le S(n_0)^{\rho^{-\gamma}}$.
\end{proposition}
\begin{proof}
Let $h_0 = \psi\,n_0^{\gamma} + \lambda$, so that $S(n_0) = e^{-h_0 T}$. By the definition of $\nu$, $\psi\,n_1^{\gamma} + \lambda = h_0\,[\nu (n_1/n_0)^{\gamma} + (1-\nu)] = h_0\,[1 - \nu(1 - (n_1/n_0)^{\gamma})]$. Substituting into $S$ gives \eqref{eq:main}. Because $\nu \in [0,1]$, the exponent lies between $(n_1/n_0)^{\gamma}$ and $1$, and $(n_1/n_0)^{\gamma} \ge \rho^{-\gamma}$ when $n_1 \ge n_0/\rho$. Since $S(n_0) \le 1$, the bounds follow.
\end{proof}
\noindent The rates, the horizon, and the team size drop out: the effect depends only on the baseline probability of evading interdiction, the share $\nu$, the compression $n_1/n_0$, and $\gamma$. With $\rho = 2$ and $\gamma = 1$, assistance can at most raise the probability of evading interdiction to its square root.

\begin{remark}[Time compression]
\label{rem:time}
If assistance also shortens preparation from $T$ to $\theta T$ with $0 < \theta \le 1$, then under \ref{a:hazard} the probability of evading interdiction is raised to the further power $\theta$, giving $S(n_0)^{\theta[1 - \nu(1 - (n_1/n_0)^{\gamma})]}$. We have no estimate of $\theta$ and set $\theta = 1$ throughout, so our estimates omit this channel.
\end{remark}

\subsection{Estimand and identification}
\label{sec:identification}

We report the attributable fraction
\begin{equation}
\mathrm{AF} = \frac{\E[H \mid \ba_1] - \E[H \mid \ba_0]}{\E[H \mid \ba_1]},
\label{eq:af}
\end{equation}
the share of harm under assistance attributable to it. Since $\ba_0$ retains ordinary non-AI means, AF does not credit AI with capability available by other routes: it is the marginal risk of assistance expressed as a share of harm, with interdiction as the existing defense, which we estimate rather than describe. Substituting one barrier at a time gives the part of AF due to each; these parts depend on the order of substitution, and we take the team barrier first. $N_M$ cancels in each part.

The barriers differ in what data can reveal. Records of planned attacks identify the team barrier. Observed plots are attempts, so their team sizes are distributed in proportion to $\pi\, r_{\ba_0}$, provided that recording does not depend on team size and that the recorded team is the required one. Outcomes and discovery routes identify $S(n)$. Completion and casualties of uninterdicted plots identify $\sigma_{\ba_0}\ell_{\ba_0}$, assuming that, among plots with the same team size, whether a plot is interdicted is unrelated to how much harm it would have caused. The threshold and completion barriers are not identified from such records, as plots never attempted leave no trace and no dataset records plotters' capabilities or AI use. To account for those, we calibrate the shift $\delta$ from controlled uplift studies and use observed gradients in completion as scenarios (Section~\ref{sec:experiments}).

\section{Experiments}
\label{sec:experiments}
\label{sec:results}

We ask one question per barrier and label each answer by the strength of its evidence: \emph{estimated} from records of planned attacks, \emph{calibrated} from controlled uplift studies through the threshold model, or \emph{scenario}, where we vary an unidentified quantity over a stated range.

\subsection{Data}
\label{sec:data}

\paragraph{Real-world data.} \emph{PIRUS-Plots} \citep{jensen2023pirusplots} records 1{,}187 premeditated extremist plots in the United States, 1974--2021, with outcome (foiled, failed, or successful), the number of individuals charged, the first route by which law enforcement learned of foiled plots, casualties, weapon, and weapons training. We exclude 116 plots in which an informant or undercover agent was involved before the plot existed, leaving 1{,}071. The \emph{Jihadi Plots in Europe Dataset} (JPED) \citep{nesser2024jped} records core cell size, outcome, casualties, and weapon for 358 plots with known cell size. From controlled uplift studies we use reported outcomes by arm: a randomised trial of offensive cyber tasks with 157 participants \citep{aguirre2026uplift}, its follow-up with an autonomous agent \citep{sperisen2026agents}, and a randomised trial of a wet-laboratory workflow \citep{hong2026measuring}. We also code the 43 misuse cases in a provider's threat report \citep{anthropic2026misuse} for whether AI replaced personnel or supplied a skill the actor lacked (Appendix~\ref{app:cases}).

\paragraph{Synthetic data.} Where no data identifies a quantity, we use a structural generator: correlated perceived and actual capability, thresholds for attempt and completion, and shifts $\beta$ and $\delta$ (Section~\ref{sec:thresholds}). Its results show which conclusions follow from the structure and which depend on magnitudes (Appendix~\ref{app:scenario}).

\subsection{Research questions}
\label{sec:rqs}

\begin{description}[leftmargin=0pt,itemsep=2pt,font=\normalfont\bfseries]
  \item[RQ1] Does assistance enlarge the population able or willing to attempt harmful tasks, and how does that scale for tasks few people can do? (Barrier 1)
  \item[RQ2] Does assistance make plots that escape interdiction more likely to work, and where in the harm distribution does that matter? (Barrier 2)
  \item[RQ3] Does assistance reduce the number of people a plot needs, and how much does that reduce interdiction? (Barrier 3)
  \item[RQ4] Taken together, what share of harm under assistance does current evidence attribute to it?
\end{description}

\subsection{RQ1: More people cross the threshold}
\label{sec:rq1}

\begin{figure}[t]
\centering
\includegraphics[width=0.92\columnwidth]{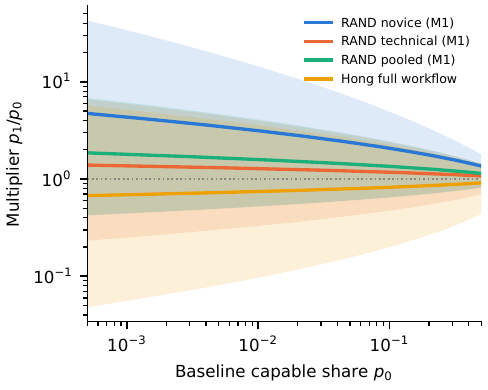}
\caption{Projected multiplier on the share of people able to complete a task ($p_1/p_0$), by how rare that capability is at baseline ($p_0$), for capability shifts calibrated from each uplift study. ``RAND'' denotes the cyber trial of \citet{aguirre2026uplift}, with M1 its easiest challenge, and ``Hong'' the wet-laboratory trial of \citet{hong2026measuring}. Bands: 95\% intervals from the studies' sampling uncertainty.}
\label{fig:rq1}
\end{figure}

Reading each study's arms as threshold crossings in a standardised capability, chat assistance implies a shift of $\hat\delta = 0.47$ standard deviations [$-0.24$, $1.26$] for novices and $0.09$ [$-0.39$, $0.57$] for technical participants on the easiest offensive cyber task \citep{aguirre2026uplift}, and $-0.11$ [$-0.77$, $0.53$] for a wet-laboratory workflow \citep{hong2026measuring}. Every interval includes zero.\footnote{The cyber study reports percentages by arm without counts; we reconstruct counts from its reported group sizes. Its pooled rates do not equal the combination of its skill-tier rates, so we rely on the tiers; the pooled calibration ($\hat\delta = 0.18$) is shown in Figure~\ref{fig:rq1} for reference.} Projected to rarer capabilities, the novice shift multiplies a 10\% capable share by 2.1, and a 1\% and 0.1\% share by 3.1 and 4.3 (Figure~\ref{fig:rq1}). This is the amplification predicted by \eqref{eq:hazard-amplification}, although the intervals include no effect.

Two results change this picture. First, the same shift has a larger effect when assistance adapts to each person's weakest capability. With three independent required capabilities, each held by 10\% of people, the novice shift multiplies the share who hold all three by 4.3 when each person's own weakest capability is lifted, against 2.0 when one fixed capability is lifted and 2.2 when the shift is spread evenly. Second, the limits of chat assistance are not the limits of AI. An agent later completed the medium and hard challenges that essentially no participant completed, each in under an hour and for under \$20 \citep{sperisen2026agents}. For such tasks, agents do not merely shift the threshold. They remove it for anyone who can run the agent.

For attempts, plots that existed only because an informant or undercover agent supplied collaborators and means add 11\% to plots that arose without them (9--17\% by team size). We use this as an analogue of activation by supplied capability rather than as a bound, because two biases push the 11\% in opposite directions: informants also persuade, which makes it too high as a measure of what supplied capability alone would activate, and they reach only the would-be plotters that law enforcement already finds, which makes it too low. In the structural generator, confidence and capability shifts compound: at 0.6 standard deviations each and a 5\% capable share, capable attempts rise 4.1- to 7.3-fold, depending on how strongly perceived and actual capability are correlated, against 2.2--3.0 and 1.7--2.5 for either shift alone, and 31--45\% of the people enabled were below both thresholds (Appendix~\ref{app:scenario}).

\subsection{RQ2: Fewer plots fail on their own}
\label{sec:rq2}

\begin{figure}[t]
\centering
\includegraphics[width=0.92\columnwidth]{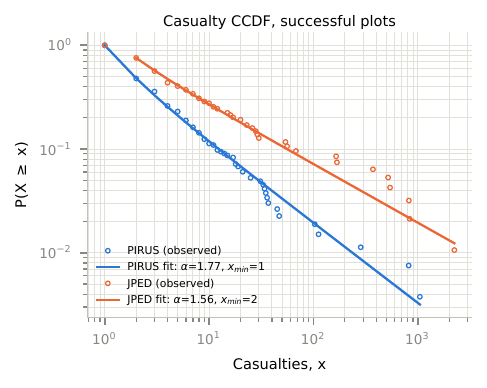}
\caption{Share of completed plots with at least $x$ casualties, $P(X \ge x)$, in PIRUS-Plots and JPED, with fitted power-law tails.}
\label{fig:rq2}
\end{figure}

A plot that escapes interdiction can still fail on its own: a device does not function, or the plan breaks down. These failures concentrate where harm concentrates. Plots using explosives, which include the deadliest attacks in both datasets, were carried out successfully in 50\% of uninterdicted attempts in PIRUS-Plots (44 of 88) and 48\% in JPED (15 of 31), against 90\% or more for firearms and bladed weapons. Harm is itself concentrated: casualties from completed plots follow a power law, $p(x) \propto x^{-\alpha}$, with $\hat\alpha = 1.77$ in PIRUS-Plots and $1.56$ in JPED, and the deadliest 1\% of completed plots account for 70\% and 49\% of all casualties (Figure~\ref{fig:rq2}).\footnote{Exponents are fitted by maximum likelihood with the tail threshold chosen by the Kolmogorov--Smirnov criterion; the power law is preferred to a lognormal in both datasets. } Below $\alpha = 2$ the mean of the fitted law does not converge, so casualty-weighted quantities here are defined on a bounded loss, and the uncapped estimates rest on a few plots (Appendix~\ref{app:estimation}). The methods that most often fail without help are also the deadliest when they work, so an assistant that helps users fix what goes wrong would raise success most where the stakes are highest.

\emph{Scenario grounded in data.} We do not observe how much AI would raise completion for these methods. A conservative case uses the gap between lone actors and groups. Among uninterdicted plots in PIRUS-Plots, 9.5\% of lone-actor plots failed through technical error against 4.1\% of group plots (odds ratio for groups 0.41 [0.19, 0.89]), a gap that a recruited specialist might have covered, although the two groups can also differ in resources, ambition, and experience. If assistance closed it, 6.1\% [1.4, 10.3] of harm from lone-actor plots under assistance would be attributable to the change. Weapons training shows a similar but insignificant gradient, and in the smaller JPED sample the lone--group gap reverses. In the structural generator, the same average uplift aimed at people just below the completion threshold raises completions 2.2--2.4 times as much as uniform uplift, and not at all when aimed at people who were already capable.

\subsection{RQ3: Fewer people are needed}
\label{sec:rq3}
\label{sec:gradient}

\begin{figure}[t]
\centering
\includegraphics[width=\columnwidth]{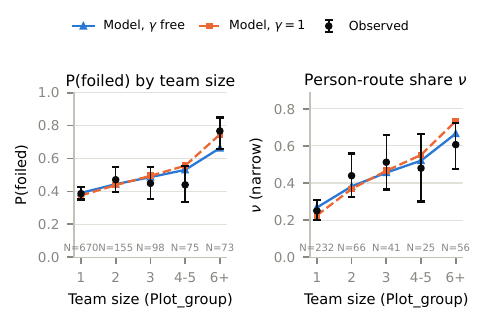}
\caption{PIRUS-Plots. Left: share of plots foiled by team size. Right: share of interdictions that ran through a person, $\nu$, under the narrow definition of person-mediated routes (Appendix~\ref{app:estimation}). Points: observed shares with Wilson 95\% intervals. Lines: fitted interdiction model, with $\gamma$ estimated (``free'') and with $\gamma = 1$.}
\label{fig:team-size}
\end{figure}

\begin{figure}[t]
\centering
\includegraphics[width=0.92\columnwidth]{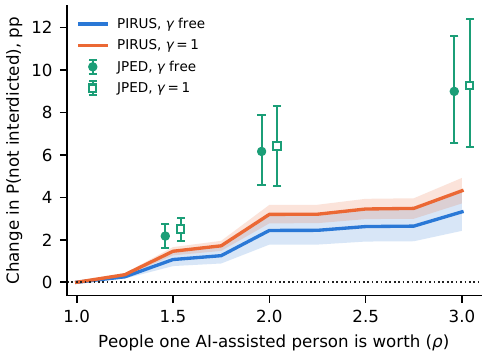}
\caption{Change in the probability that a plot is not interdicted when one assisted person does the work of $\rho$. PIRUS-Plots: structural estimate, bootstrap 95\% bands. JPED: reduced-form estimate at $\rho \in \{1.5, 2, 3\}$. Steps reflect integer team sizes.}
\label{fig:headline}
\end{figure}

Interdiction rises with the number of people involved (Figure~\ref{fig:team-size}). In PIRUS-Plots the share of plots foiled rises from 0.39 for lone actors to 0.77 for groups of six or more, and the share of interdictions that ran through a person from 0.25 to 0.61; each additional member adds exposure, less than the one before ($\hat\gamma = 0.75$ [0.60, 0.96]). In JPED, lone plots were foiled in 43\% of cases and group plots in 78--93\%. With $\rho = 2$, team compression raises the probability that a plot evades interdiction by 2.4--3.2 percentage points in PIRUS-Plots and 6.2--6.4 in JPED, depending on whether $\gamma$ is estimated or fixed at 1, so that it accounts for 4--5\% and about 14\% of the plots that evade interdiction under assistance; Figure~\ref{fig:headline} shows the change across $\rho$. Weighted by casualties on a loss capped at the 99th percentile, the shares are 4\% and 35\%. Without the cap they are 9--12\% and 39--45\%, but the fitted casualty law has no finite mean, so those figures describe this sample rather than estimate a population quantity. The U.S. weighted share rests on a few mass-casualty attacks and falls to 2--7\% without them, while the European share stays at 32--35\% (Appendix~\ref{app:estimation}). In the provider's case reports, 12 of 43 misuse cases state that AI replaced personnel or did work that would otherwise need a team, against 3 in which AI supplied a skill the actor lacked.

\subsection{RQ4: The combined effect}
\label{sec:rq4}

\begin{table}[t]
\caption{Percentage of plots evading interdiction (Plots) and of casualties (Harm) under assistance that is attributable to it, $\rho = 2$, $\gamma$ estimated. Teams: estimated team barrier. + Attempts: adds attempts at the rate implied by informant-generated plots in the U.S. data. Bootstrap 95\% intervals over plots; they do not include uncertainty in that rate or in $\rho$, and the Harm intervals are unreliable under heavy tails (Appendix~\ref{app:estimation}).}
\label{tab:combined}
\begin{center}
\footnotesize
\setlength{\tabcolsep}{2.5pt}
\begin{tabular}{llcc}
\textbf{Data} & \textbf{Measure} & \textbf{Teams} & \textbf{+ Attempts} \\
\hline
U.S. & Plots & 4 [3, 5] & 13 [12, 15] \\
U.S. & Harm & 9 [3, 13] & 19 [12, 24] \\
Europe & Plots & 14 [11, 17] & 23 [20, 26] \\
Europe & Harm & 39 [20, 56] & 45 [29, 60] \\
\end{tabular}
\end{center}
\end{table}

Table~\ref{tab:combined} combines the estimated team barrier with the sting analogue for additional attempts. If one assisted person does the work of two, and supplied capability activates latent plots at the rate informant-generated plots imply, assistance would account for 13\% of the plots that evade interdiction in the United States and 23\% in Europe. Weighted by casualties, the shares are 19\% and 45\%, with the caveat that casualty weights rest on few events. Completion gains (RQ2) would add to the harm share, most in the deadliest methods. We do not fold in the threshold shifts calibrated from chat-assisted studies, whose intervals include zero, or the effect of agents, for which no rate is available; both would raise these figures.

\section{Limitations and Implications}
\label{sec:discussion}

\paragraph{Sign and magnitude.} The direction of the team result is robust: the gradient appears in two independent datasets, survives every variant in Table~\ref{tab:robust}, and the estimator recovers it without bias in simulation. The magnitude is not. It rests on an assumed $\rho$, and three features of the data limit it. Part of the gradient is mechanical: the discovery route ``an individual within the group'' can only occur when $n \ge 2$, and without it $\hat\gamma$ falls from 0.75 to 0.56 and the effect at $\rho = 2$ from 2.4 to 1.5 percentage points. The casualty-weighted figures rest on a handful of events, falling from 9.1\% to 2.4\% in the U.S. data when the three deadliest plots are removed. And the model is calibrated on violent plots, where exposure runs through people, while the uplift evidence is strongest for cyber operations, where it runs through technical traces. Three inputs are transported from other settings: $\rho$ from legitimate teamwork, $\delta$ from proxy tasks, and the rate of additional attempts from informant-led operations; the coded case reports were selected by a provider, and their substitution claims are assessments rather than headcounts. Conclusions that need only the sign are supported; conclusions calibrated to the magnitude are not.

\paragraph{A general measurement problem.} These limits are not peculiar to our data. The comparison the question demands is between two regimes for the same plot, and no record contains both. The population that matters produces no events: plots never attempted leave no trace, and no dataset records plotters' capabilities or their use of AI, so the threshold and completion barriers are unidentified from any conceivable plot database rather than merely from ours. Expected harm is itself ill-conditioned. The fitted casualty law, $p(x) \propto x^{-\alpha}$ with $\hat\alpha < 2$, has no finite mean, so an absolute expected loss is not a well-defined target and the ordinary bootstrap is inconsistent. We therefore report a ratio of expected harms, invariant to a common rescaling of the loss, and define it on a bounded loss. The informative records are held by law enforcement and by providers, and the most diagnostic measurement, which binding capability assistance actually supplied, is close to operational detail. These are reasons to choose an estimand and label the strength of each answer, as we do, rather than reasons to wait for better data. They are also an argument for changing what is measured and recorded, which we take up below.

\paragraph{Diffusion without frontier progress.} A plateau in frontier capability does not imply a plateau in accessibility. Existing capabilities continue to diffuse through cheaper inference, local deployment, agent scaffolding, and interfaces that remove deployment expertise, gains that model-level governance does not capture \citep{goemans2026nonmodel}. Between the chat assistants of 2025 and the agents of 2026, the harder challenges of the same cyber study went from out of reach to solved \citep{aguirre2026uplift,sperisen2026agents}. Local deployment is increasingly accessible, and removes provider-side monitoring, one of the non-person routes to interdiction; this would lower $\lambda$, a channel we hold fixed.

\paragraph{Few incidents, weak evidence.} The limited number of observed high-consequence AI-enabled incidents does not yet contradict these estimates. Exposure to agentic systems has been short, preparation takes time, and detection and attribution lag. Successful covert activity is systematically less likely to come to light than activity that fails, and where an incident is discovered, the part AI played in it may go unrecorded. Harm is also so concentrated (Section~\ref{sec:rq2}) that a change in expected harm can go unobserved for years. Historical base rates are in any case a weaker guide once a technology changes who can act: the absence of past incidents says little about a regime that did not exist when the records were made.

\paragraph{No offense--defense symmetry.} There is no underlying symmetry between offense and defense. AI can make a harmful activity feasible without creating any signal that a defensive system can observe, especially when models run locally or offline, and law enforcement must find rare harmful cases among large amounts of benign activity, where false positives are costly. Defensive adoption is also slower, because agencies face procurement, integration, legal, privacy, and evidentiary constraints that offenders do not: Europol describes police adoption as limited by compliance with the EU AI Act and by constrained budgets and personnel \citep{europol2024aipolicing}, and the absence of standard quality assurance makes AI tools hard to adopt where reliability is essential, a constraint attackers do not share \citep{iasr2026}. Our estimand is one-sided by construction, measuring the offender's gain and holding defenses fixed, so it cannot rank defenses; what it can say is that a better defensive model does not imply that the additional activity will be detected.

\paragraph{Measuring team displacement.} Proposition~\ref{prop:main} fixes the team effect with four quantities, and records of planned attacks supply three. The exception is $\rho$, and the estimates scale on it: in the U.S. data the change runs from 1.1--1.5 percentage points at $\rho = 1.5$ to 3.3--4.3 at $\rho = 3$. Uplift studies cannot supply it, because they score performance on a task rather than coverage of a team's roles. \citet{chan2026biosecurity} likewise argue that uplift varies across actors and should be measured separately at stages such as planning, troubleshooting, and recovery from failure; we ask for the complementary quantity, how much of a multi-role workflow one assisted person covers.

We therefore propose a role-ablation arm: build the task as separable roles---planning, critique, procurement, diagnosis, execution---and report in aggregate which a system covers, and whether it covers each participant's weakest. Fixed-task designs understate: assistance aimed at each person's weakest role has a larger effect than the same capability lifted in everyone (Section~\ref{sec:rq1}). Coverage is a property of the system; $\rho$ is not, so the conversion belongs with the plot records. The AI Act obliges providers of models with systemic risk to assess those risks and their sources, and its code of practice separates evaluation from risk modelling and from estimating harm, without saying how \citep{euaiact2024,eucop2025}.

\paragraph{Aiming prevention.} Compression acts only through the person-mediated route, which accounts for $\hat\nu = 0.37$ of interdictions overall and rises from 0.25 for lone actors to 0.61 for groups of six or more. If assistance shrinks a team it removes not only a capability barrier but a detection opportunity, so prevention weighted towards human sources is the most exposed to it, for any $\rho > 1$ and independently of the contested magnitude. The response need not be broader surveillance. It can be friction at what assistance cannot supply: physical materials, equipment, and regulated inputs, together with the procurement and payment traces they leave. Provider-side detection still matters where models are reached through a provider \citep{anthropic2026sept}, with appropriate privacy safeguards, even as uncensored and self-hosted models spread. Effort is best concentrated where losses concentrate: the methods that most often fail unaided are also the deadliest when they work (Section~\ref{sec:rq2}), so the capability that matters there is diagnosis and recovery from error, not recall of information. Sector-specific work is then needed to say where substitution bites and which safeguards bind, as \citet{chan2026biosecurity} do for biological AI through an actor-responsibility matrix, alongside cross-border sharing of defensive knowledge in forms that do not publish operational detail.

\section{Conclusion}
\label{sec:conclusion}

The risk examined here requires neither autonomous AI nor a rise in malicious intent. It requires only that assistance carries more people over a capability threshold, helps more plots work, or lets a plot proceed with fewer people. We formalised these three barriers and showed that the effect of replacing collaborators is fixed by quantities that records of planned attacks already contain. If one assisted person did the work of two, a ratio transported from studies of legitimate teamwork, team compression would account for 4--5\% of the plots that evade interdiction in the United States and about 14\% in Europe, and more when weighted by casualties. The direction of that effect is better supported than its size, and the quantity that decides the size, how much of a team a system can replace, is the one nobody measures. Measuring it would do more for this question than another evaluation of a single task. The other two barriers rest on calibrated projections and scenarios, and a multi-stage model of plot progression and data on cyber operations remain open (Appendix~\ref{app:extensions}).

\paragraph{Substitution, not autonomy.} The near-term question is not whether a system will act on its own, but what follows when it covers a role that a person used to fill: the one who knew the chemistry, who saw the flaw in the plan, who worked out why the device did not fire, or who understood an ageing control system well enough to see what it left exposed. Each of those people was also a way the plot could end, and in these records the larger the group, the more often it ended that way, from a quarter of interdictions for lone actors to three in five for groups of six or more. A system need not be autonomous, or even remarkable, to raise expected harm. It needs only to make one of those people unnecessary.

\paragraph{AI use statement.} We used generative AI tools to assist with code development, identify relevant literature, and develop plotting code for figures. All AI-assisted work was reviewed by the authors, who take full responsibility for the final content of the paper, including its code, references, figures, and scientific claims.


\bibliography{refs}

\begin{thebibliography}{42}
\providecommand{\natexlab}[1]{#1}

\bibitem[{Aguirre et~al.(2026)Aguirre, van Soest, Sperisen, Lopez, Kong,
  Seri-Levi, Caridi-Doyle, Moisan, Reid, and Graham}]{aguirre2026uplift}
Aguirre, J.; van Soest, H.; Sperisen, B.; Lopez, Z.; Kong, N.; Seri-Levi, A.;
  Caridi-Doyle, J.; Moisan, E.; Reid, W.~M.; and Graham, E. 2026.
\newblock Investigating the Potential Use of Frontier {AI} Models for Offensive
  Cyberattacks: A Human Uplift Study.
\newblock Technical Report RR-A3892-1, RAND Corporation.

\bibitem[{{Anthropic}(2026{\natexlab{a}})}]{anthropic2026misuse}
{Anthropic}. 2026{\natexlab{a}}.
\newblock Detecting and Countering Misuse of {AI}: {September} 2026.
\newblock Technical report, Anthropic.

\bibitem[{{Anthropic}(2026{\natexlab{b}})}]{anthropic2026sept}
{Anthropic}. 2026{\natexlab{b}}.
\newblock Detecting and Countering Misuse of {AI}: September 2026.
\newblock Threat intelligence report, Anthropic.

\bibitem[{Baccara and Bar-Isaac(2008)}]{baccara2008organize}
Baccara, M.; and Bar-Isaac, H. 2008.
\newblock How to Organize Crime.
\newblock \emph{Review of Economic Studies}, 75(4): 1039--1067.

\bibitem[{Becker et~al.(2025)Becker, Rush, Barnes, and
  Rein}]{metr2025developers}
Becker, J.; Rush, N.; Barnes, E.; and Rein, D. 2025.
\newblock Measuring the Impact of Early-2025 {AI} on Experienced Open-Source
  Developer Productivity.
\newblock ArXiv:2507.09089.

\bibitem[{Ben Ouagrham-Gormley(2014)}]{benouagrhamgormley2014barriers}
Ben Ouagrham-Gormley, S. 2014.
\newblock \emph{Barriers to Bioweapons: The Challenges of Expertise and
  Organization for Weapons Development}.
\newblock Cornell University Press.
\newblock ISBN 9780801452888.

\bibitem[{Bengio et~al.(2026)}]{iasr2026}
Bengio, Y.; et~al. 2026.
\newblock International {AI} Safety Report 2026.
\newblock Technical report, International AI Safety Report.
\newblock ArXiv:2602.21012.

\bibitem[{Byman and Subrahmanian(2026)}]{byman2026csis}
Byman, D.; and Subrahmanian, V.~S. 2026.
\newblock Artificial Intelligence and the Future of Terrorism.
\newblock {CSIS} brief, Center for Strategic and International Studies.

\bibitem[{Chan, Karatzikos, and
  Georgakopoulos-Soares(2026)}]{chan2026biosecurity}
Chan, C. S.~Y.; Karatzikos, A.; and Georgakopoulos-Soares, I. 2026.
\newblock Artificial Intelligence and Biosecurity: Capabilities, Threat
  Pathways, and Defense-in-Depth Governance.
\newblock ArXiv:2609.16213.

\bibitem[{Dell'Acqua et~al.(2025)Dell'Acqua, Ayoubi, Lifshitz, Sadun, Mollick,
  Mollick, Han, Goldman, Nair, Taub, and Lakhani}]{dellacqua2025cybernetic}
Dell'Acqua, F.; Ayoubi, C.; Lifshitz, H.; Sadun, R.; Mollick, E.; Mollick, L.;
  Han, Y.; Goldman, J.; Nair, H.; Taub, S.; and Lakhani, K.~R. 2025.
\newblock The Cybernetic Teammate: A Field Experiment on Generative {AI}
  Reshaping Teamwork and Expertise.
\newblock Working Paper 25-043, Harvard Business School.

\bibitem[{{European Commission}(2025)}]{eucop2025}
{European Commission}. 2025.
\newblock Code of Practice for General-Purpose {AI} Models: Safety and Security
  Chapter.
\newblock Technical report, European Commission.
\newblock Final version, 10 July 2025.

\bibitem[{{European Parliament and Council of the European
  Union}(2024)}]{euaiact2024}
{European Parliament and Council of the European Union}. 2024.
\newblock Regulation ({EU}) 2024/1689 Laying Down Harmonised Rules on
  Artificial Intelligence ({Artificial} {Intelligence} {Act}).
\newblock Official Journal of the European Union, 12 July 2024.

\bibitem[{{Europol}(2025)}]{europol2025socta}
{Europol}. 2025.
\newblock European Union Serious and Organised Crime Threat Assessment: The
  Changing {DNA} of Serious and Organised Crime.
\newblock Technical report, Europol.

\bibitem[{{Europol Innovation Lab}(2024)}]{europol2024aipolicing}
{Europol Innovation Lab}. 2024.
\newblock {AI} and Policing: The Benefits and Challenges of Artificial
  Intelligence for Law Enforcement.
\newblock Observatory report, Europol.
\newblock Doi:10.2813/0321023.

\bibitem[{Fourie(2026)}]{fourie2026research}
Fourie, J. 2026.
\newblock {AI} and the Research Team.
\newblock ArXiv:2608.08437.

\bibitem[{Goemans et~al.(2026)Goemans, Altman, Dreksler, Freund, Gandhi, Wang,
  Cogan, Krier, Brady, Ho, and Dafoe}]{goemans2026nonmodel}
Goemans, A.; Altman, D.; Dreksler, N.; Freund, J.; Gandhi, M.; Wang, Z.; Cogan,
  S.; Krier, S.; Brady, D.; Ho, L.; and Dafoe, A. 2026.
\newblock Comprehensive {AI} Governance Requires Addressing Non-Model Gains.
\newblock In \emph{Proceedings of the 43rd International Conference on Machine
  Learning (ICML)}.

\bibitem[{{Google Threat Intelligence Group}(2025)}]{gtig2025adversarial}
{Google Threat Intelligence Group}. 2025.
\newblock Adversarial Misuse of Generative {AI}.
\newblock Technical report, Google.

\bibitem[{Grimes(2016)}]{grimes2016viability}
Grimes, D.~R. 2016.
\newblock On the Viability of Conspiratorial Beliefs.
\newblock \emph{PLOS ONE}, 11(1): e0147905.
\newblock Correction: PLOS ONE 11(3): e0151003.

\bibitem[{Hong et~al.(2026)Hong, Kleinman, Mathiowetz, Howes, Cohen, Ganta,
  Letizia, Liao, Pahari, Roberts-Gaal, Righetti, and
  Torres}]{hong2026measuring}
Hong, S.~Z.; Kleinman, A.; Mathiowetz, A.; Howes, A.; Cohen, J.; Ganta, S.;
  Letizia, A.; Liao, D.; Pahari, D.; Roberts-Gaal, X.; Righetti, L.; and
  Torres, J. 2026.
\newblock Measuring Mid-2025 {LLM}-Assistance on Novice Performance in Biology.
\newblock ArXiv:2602.16703.

\bibitem[{Jensen and LaFree(2023)}]{jensen2023pirusplots}
Jensen, M.; and LaFree, G. 2023.
\newblock The Mobilization Puzzle: How Individual, Group, and Situational
  Dynamics Produce Extremist Outcomes, {United States}, 1974--2021.
\newblock ICPSR 38918, doi:10.3886/ICPSR38918.v1.

\bibitem[{Jones, Dragan, and Steinhardt(2025)}]{jones2025combinations}
Jones, E.; Dragan, A.; and Steinhardt, J. 2025.
\newblock Adversaries Can Misuse Combinations of Safe Models.
\newblock In \emph{Proceedings of the 42nd International Conference on Machine
  Learning (ICML)}.

\bibitem[{Ju and Aral(2025)}]{ju2025collaborating}
Ju, H.; and Aral, S. 2025.
\newblock Collaborating with {AI} Agents: Field Experiments on Teamwork,
  Productivity, and Performance.
\newblock ArXiv:2503.18238.

\bibitem[{Kamachee et~al.(2026)Kamachee, Weinstock, Juelich, Raedler, Racine,
  and Casper}]{kamachee2026premortem}
Kamachee, M.; Weinstock, J.; Juelich, A.; Raedler, J.; Racine, E.; and Casper,
  S. 2026.
\newblock A Pre-mortem on the First Major {AI}-Enabled Terrorism Event and the
  Choices That Could Enable It: Plus 9 Predictions.
\newblock Report, Belfer Center for Science and International Affairs, Harvard
  Kennedy School.

\bibitem[{Kapoor et~al.(2024)Kapoor, Bommasani, Klyman, Longpre, Ramaswami,
  Cihon, Hopkins, Bankston, Biderman, Bogen, Chowdhury, Engler, Henderson,
  Jernite, Lazar, Maffulli, Nelson, Pineau, Skowron, Song, Storchan, Zhang, Ho,
  Liang, and Narayanan}]{kapoor2024societal}
Kapoor, S.; Bommasani, R.; Klyman, K.; Longpre, S.; Ramaswami, A.; Cihon, P.;
  Hopkins, A.; Bankston, K.; Biderman, S.; Bogen, M.; Chowdhury, R.; Engler,
  A.; Henderson, P.; Jernite, Y.; Lazar, S.; Maffulli, S.; Nelson, A.; Pineau,
  J.; Skowron, A.; Song, D.; Storchan, V.; Zhang, D.; Ho, D.~E.; Liang, P.; and
  Narayanan, A. 2024.
\newblock On the Societal Impact of Open Foundation Models.
\newblock ArXiv:2403.07918.

\bibitem[{Lin et~al.(2024)Lin, Cui, Liao, and Wang}]{lin2024malla}
Lin, Z.; Cui, J.; Liao, X.; and Wang, X. 2024.
\newblock Malla: Demystifying Real-world Large Language Model Integrated
  Malicious Services.
\newblock In \emph{33rd USENIX Security Symposium (USENIX Security 24)},
  4693--4710. Philadelphia, PA: USENIX Association.
\newblock ISBN 978-1-939133-44-1.

\bibitem[{Lindelauf, Borm, and Hamers(2009)}]{lindelauf2009secrecy}
Lindelauf, R.; Borm, P.; and Hamers, H. 2009.
\newblock The Influence of Secrecy on the Communication Structure of Covert
  Networks.
\newblock \emph{Social Networks}, 31(2): 126--137.

\bibitem[{MacKenzie and Spinardi(1995)}]{68aa62e6-d26e-36cc-aa64-668c2148ea18}
MacKenzie, D.; and Spinardi, G. 1995.
\newblock Tacit Knowledge, Weapons Design, and the Uninvention of Nuclear
  Weapons.
\newblock \emph{American Journal of Sociology}, 101(1): 44--99.

\bibitem[{Morselli, Gigu{\`e}re, and Petit(2007)}]{morselli2007efficiency}
Morselli, C.; Gigu{\`e}re, C.; and Petit, K. 2007.
\newblock The Efficiency/Security Trade-off in Criminal Networks.
\newblock \emph{Social Networks}, 29(1): 143--153.

\bibitem[{Mouton, Lucas, and Guest(2024)}]{mouton2024operational}
Mouton, C.~A.; Lucas, C.; and Guest, E. 2024.
\newblock The Operational Risks of {AI} in Large-Scale Biological Attacks:
  Results of a Red-Team Study.
\newblock Technical Report RR-A2977-2, RAND Corporation.

\bibitem[{Nesser(2024)}]{nesser2024jped}
Nesser, P. 2024.
\newblock Introducing the Jihadi Plots in {Europe} Dataset ({JPED}).
\newblock \emph{Journal of Peace Research}, 61(2): 317--329.

\bibitem[{O'Boyle~Jr. and Aguinis(2012)}]{oboyle2012best}
O'Boyle~Jr., E.; and Aguinis, H. 2012.
\newblock The Best and the Rest: Revisiting the Norm of Normality of Individual
  Performance.
\newblock \emph{Personnel Psychology}, 65(1): 79--119.

\bibitem[{Phuong et~al.(2024)Phuong, Aitchison, Catt, Cogan, Kaskasoli,
  Krakovna, Lindner, Rahtz, Assael, Hodkinson, Howard, Lieberum, Kumar,
  Abi~Raad, Webson, Ho, Lin, Farquhar, Hutter, Del{\'e}tang, Ruoss, El-Sayed,
  Brown, Dragan, Shah, Dafoe, and Shevlane}]{phuong2024evaluating}
Phuong, M.; Aitchison, M.; Catt, E.; Cogan, S.; Kaskasoli, A.; Krakovna, V.;
  Lindner, D.; Rahtz, M.; Assael, Y.; Hodkinson, S.; Howard, H.; Lieberum, T.;
  Kumar, R.; Abi~Raad, M.; Webson, A.; Ho, L.; Lin, S.; Farquhar, S.; Hutter,
  M.; Del{\'e}tang, G.; Ruoss, A.; El-Sayed, S.; Brown, S.; Dragan, A.; Shah,
  R.; Dafoe, A.; and Shevlane, T. 2024.
\newblock Evaluating Frontier Models for Dangerous Capabilities.
\newblock ArXiv:2403.13793.

\bibitem[{Putter, Fiocco, and Geskus(2007)}]{putter2007competing}
Putter, H.; Fiocco, M.; and Geskus, R.~B. 2007.
\newblock Tutorial in Biostatistics: Competing Risks and Multi-State Models.
\newblock \emph{Statistics in Medicine}, 26(11): 2389--2430.

\bibitem[{Qi et~al.(2024)Qi, Zeng, Xie, Chen, Jia, Mittal, and
  Henderson}]{qi2024finetuning}
Qi, X.; Zeng, Y.; Xie, T.; Chen, P.-Y.; Jia, R.; Mittal, P.; and Henderson, P.
  2024.
\newblock Fine-tuning Aligned Language Models Compromises Safety, Even When
  Users Do Not Intend To!
\newblock In \emph{International Conference on Learning Representations}.

\bibitem[{Reuter(1983)}]{reuter1983disorganized}
Reuter, P. 1983.
\newblock \emph{Disorganized Crime: The Economics of the Visible Hand}.
\newblock MIT Press.

\bibitem[{Righetti(2025)}]{righetti2025dualuse}
Righetti, L. 2025.
\newblock Dual-Use {AI} Capabilities and the Risk of Bioterrorism: Converting
  Capability Evaluations to Risk Assessments.
\newblock Technical report, Centre for the Governance of AI.

\bibitem[{Shevlane et~al.(2023)Shevlane, Farquhar, Garfinkel, Phuong,
  Whittlestone, Leung, Kokotajlo, Marchal, Anderljung, Kolt, Ho, Siddarth,
  Avin, Hawkins, Kim, Gabriel, Bolina, Clark, Bengio, Christiano, and
  Dafoe}]{shevlane2023model}
Shevlane, T.; Farquhar, S.; Garfinkel, B.; Phuong, M.; Whittlestone, J.; Leung,
  J.; Kokotajlo, D.; Marchal, N.; Anderljung, M.; Kolt, N.; Ho, L.; Siddarth,
  D.; Avin, S.; Hawkins, W.; Kim, B.; Gabriel, I.; Bolina, V.; Clark, J.;
  Bengio, Y.; Christiano, P.; and Dafoe, A. 2023.
\newblock Model Evaluation for Extreme Risks.
\newblock ArXiv:2305.15324.

\bibitem[{Sperisen et~al.(2026)Sperisen, Aguirre, van Soest, and
  Lopez}]{sperisen2026agents}
Sperisen, B.; Aguirre, J.; van Soest, H.; and Lopez, Z. 2026.
\newblock {AI} Agents Put Offensive Cyber within Reach of Novices: Comparing
  the Performance of {AI} Agents to Humans in Offensive Cyber Operations.
\newblock Technical Report RR-A3892-2, RAND Corporation.

\bibitem[{Vaccaro, Almaatouq, and Malone(2024)}]{vaccaro2024combinations}
Vaccaro, M.; Almaatouq, A.; and Malone, T. 2024.
\newblock When Combinations of Humans and {AI} Are Useful: A Systematic Review
  and Meta-Analysis.
\newblock \emph{Nature Human Behaviour}, 8: 2293--2303.

\bibitem[{van Elteren, Vasconcelos, and Lees(2024)}]{vanelteren2024criminal}
van Elteren, C.; Vasconcelos, V.~V.; and Lees, M. 2024.
\newblock Criminal Organizations Exhibit Hysteresis, Resilience, and Robustness
  by Balancing Security and Efficiency.
\newblock \emph{Scientific Reports}, 14: 17678.
\newblock Doi:10.1038/s41598-024-68445-0.

\bibitem[{Williams et~al.(2025)Williams, Righetti, Rosenberg, Ceppas~de Castro,
  Kuusela, Britt, Soice, Morales, Sanders, Donoughe, Black, Karger, and
  Tetlock}]{fri2025biorisk}
Williams, B.; Righetti, L.; Rosenberg, J.; Ceppas~de Castro, R.; Kuusela, O.;
  Britt, R.; Soice, E.; Morales, A.; Sanders, J.; Donoughe, S.; Black, J.;
  Karger, E.; and Tetlock, P.~E. 2025.
\newblock Forecasting {LLM}-Enabled Biorisk and the Efficacy of Safeguards.
\newblock Technical report, Forecasting Research Institute.

\bibitem[{Zhang et~al.(2026)Zhang, Knight, Kruus, Hausenloy, Medeiros, Li, Kim,
  Orlovskiy, Breen, Cai, G{\"o}tting, Liu, Nedungadi, Rodriguez, He, Shaaban,
  Wang, Donoughe, and Michael}]{zhang2026llmuplift}
Zhang, C. B.~C.; Knight, C.~Q.; Kruus, N.; Hausenloy, J.; Medeiros, P.; Li, N.;
  Kim, A.; Orlovskiy, Y.; Breen, C.; Cai, B.; G{\"o}tting, J.; Liu, A.~B.;
  Nedungadi, S.; Rodriguez, P.; He, Y.~Y.; Shaaban, M.; Wang, Z.; Donoughe, S.;
  and Michael, J. 2026.
\newblock {LLM} Novice Uplift on Dual-Use, In Silico Biology Tasks.
\newblock ArXiv:2602.23329.

\end{thebibliography}

\setcounter{secnumdepth}{2} 

\appendix
\section*{Technical Appendix}

\section{Estimating the Team Barrier}
\label{app:estimation}

\subsection{Estimation}
\label{sec:estimation}

We estimate the hazards of \ref{a:hazard} by maximum likelihood. Absorbing $T$ into the rates, write $h_i = \psi\,n_i^{\gamma} + \lambda$. Because $T$ is absorbed, $\hat\gamma$ describes how the exposure accumulated over a plot's preparation grows with team size, combining the rate of exposure with any dependence of preparation time on team size; the counterfactual in \eqref{eq:main} then assumes that a compressed team accumulates the exposure of a team of its new size. With discovery routes (PIRUS-Plots), we maximise
\begin{equation}
\prod_{i} \bigl(1 - e^{-h_i}\bigr)^{F_i} \bigl(e^{-h_i}\bigr)^{1-F_i}
\prod_{i \in \mathcal{R}} \Bigl(\tfrac{\psi\,n_i^{\gamma}}{h_i}\Bigr)^{P_i} \Bigl(\tfrac{\lambda}{h_i}\Bigr)^{1-P_i},
\label{eq:likelihood}
\end{equation}
where $F_i$ indicates that plot $i$ was foiled, $\mathcal{R}$ is the set of foiled plots with a known route, and $P_i$ indicates a person-mediated route. We classify a route as person-mediated if law enforcement first learned of the plot from a family member or friend, from an individual within the group, or through an informant or undercover agent; reports by bystanders and victims are not person-mediated in the main analysis. Of the 1{,}071 plots, 465 were foiled and 420 of these have a known route; omitting the second product for the other 45 assumes that whether a route is recorded is unrelated to the route and to team size among foiled plots. Without routes (JPED), only the first product is available. Variation in team size still identifies $\gamma$, but the split between $\psi$ and $\lambda$ is weakly identified, and the fit reaches the boundary $\lambda \to 0$. We therefore read the JPED fit as a \emph{reduced-form} estimate of how total interdiction depends on team size, and the PIRUS-Plots fit as a \emph{structural} estimate in which only the person-mediated route responds to $n$.

Lone actors cannot shrink, so they contribute to the denominator of the attributable fraction only. Intervals are nonparametric bootstrap percentiles over plots, refitting the hazards and recomputing the loss weights in each replicate (500 replicates for PIRUS-Plots, 1{,}000 for JPED, and 300 for the variants in Table~\ref{tab:robust}; fixed seed). Replicates in which a team-size class contains no uninterdicted plot, so that its loss weight is undefined, are dropped. The intervals describe sampling variability given the model, not uncertainty about $\rho$, which we vary explicitly. Two caveats apply. Casualties have a fitted exponent below 2 (Section~\ref{sec:rq2}), where $p(x) \propto x^{-\alpha}$, so the mean of the fitted law does not converge and the ordinary bootstrap is not consistent for the casualty-weighted estimates. The attributable fraction is a ratio of weighted sums and is unchanged by a common rescaling of the loss weights, so an infinite first moment does not by itself make it ill-posed; what remains fragile is the relative weight across team-size bins, which rests on a few events. Capping the loss restores a finite target, so the capped-casualty estimates in Section~\ref{sec:robust} are the primary casualty-weighted result and the uncapped intervals are indicative at best. The JPED fit also reaches the boundary $\lambda \to 0$ in many replicates, where the usual bootstrap asymptotics do not apply. All computations run on a single laptop CPU in minutes. PIRUS-Plots was obtained from ICPSR (study 38918) and JPED from the replication archive of its introducing article, each under the provider's terms of use.

\subsection{Organisational attributable fraction}
\label{app:effect}

The part of \eqref{eq:af} due to the team barrier is estimated over observed plots $i$ by
\begin{equation}
\widehat{\mathrm{AF}}_{\mathrm{org}} = \frac{\sum_i c(n_{0,i})\,[\hat S(n_{1,i}) - \hat S(n_{0,i})]}{\sum_i c(n_{0,i})\,\hat S(n_{1,i})},
\label{eq:af-hat}
\end{equation}
where $c(n_0)$ is the mean number of casualties (killed plus wounded) among uninterdicted plots in the same team-size class (1, 2, 3, 4--5, 6+). With $c \equiv 1$, harm is the number of plots that evade interdiction; with casualty weights, it is casualties. The observed plots supply $\pi\, r_{\ba_0}$, so $c$ stands in only for $\sigma_{\ba_0}\ell_{\ba_0}$. Applying $c(n_0)$ to interdicted plots imputes the harm they would have caused, under the assumption stated in Section~\ref{sec:identification}.

\begin{table*}[t]
\caption{Organisational attributable fraction at $\rho = 2$, estimated by \eqref{eq:af-hat}. $\Delta S$: change in the probability that a plot is not interdicted, in percentage points. Plots: every plot counts equally ($c \equiv 1$). Harm: plots weighted by casualties. Bootstrap 95\% intervals.}
\label{tab:headline}
\begin{center}
\small
\begin{tabular}{llccc}
& & & \multicolumn{2}{c}{$\widehat{\mathrm{AF}}_{\mathrm{org}}$ (\%)} \\
\textbf{Data} & $\gamma$ & $\Delta S$ (pp) & Plots & Harm \\
\hline
PIRUS-Plots & estimated & 2.4 [1.8, 3.2] & 4.1 [3.0, 5.4] & 9.1 [2.9, 13.3] \\
PIRUS-Plots & 1 & 3.2 [2.8, 3.6] & 5.3 [4.5, 6.1] & 12.0 [2.6, 16.1] \\
JPED & estimated & 6.2 [4.6, 7.9] & 14.1 [11.0, 17.5] & 39.4 [20.2, 55.9] \\
JPED & 1 & 6.4 [4.5, 8.3] & 14.5 [10.5, 18.1] & 45.1 [18.8, 62.8] \\
\end{tabular}
\end{center}
\end{table*}

Table~\ref{tab:headline} reports $\widehat{\mathrm{AF}}_{\mathrm{org}}$ at $\rho = 2$. Across $\rho$ (Figure~\ref{fig:headline}), the change in the probability of evading interdiction is 1.1--1.5 points in PIRUS-Plots and 2.2--2.5 in JPED at $\rho = 1.5$, and 3.3--4.3 and 9.0--9.3 at $\rho = 3$. Weighting by casualties roughly doubles the fraction in PIRUS-Plots and nearly triples it in JPED, because the deadliest plots in both datasets were carried out by groups, whose teams can shrink, while most lone-actor plots caused few casualties. In PIRUS-Plots, uninterdicted plots by teams of four or five caused 44.7 casualties on average, against 2.7 for lone actors; in JPED, plots by cells of six or more caused 499, against 17. The unweighted estimates are small mainly because most plots in PIRUS-Plots (63\%) involve one person, whose team cannot shrink; JPED has more group plots (48\%) and a steeper gradient.

\subsection{Robustness}
\label{sec:robust}

\begin{table*}[t]
\caption{Robustness of the PIRUS-Plots estimates. $\Delta$ is the change in the probability of evading interdiction at $\rho = 2$, in percentage points, with $\gamma$ estimated and with $\gamma = 1$.}
\label{tab:robust}
\begin{center}
\small
\begin{tabular}{lcccc}
\textbf{Variant} & $\nu$ & $\hat\gamma$ & $\Delta_{\hat\gamma}$ & $\Delta_{\gamma=1}$ \\
\hline
Main & 0.37 & 0.75 & 2.4 & 3.2 \\
Without the within-group route & 0.30 & 0.56 & 1.5 & 2.7 \\
With state-generated plots & 0.40 & 0.74 & 2.7 & 3.6 \\
Bystander reports as person-mediated & 0.73 & 0.35 & 2.0 & 5.5 \\
Without teams of 12 or more & 0.36 & 0.80 & 2.4 & 3.0 \\
\end{tabular}
\end{center}
\end{table*}

Table~\ref{tab:robust} varies the main choices. The most consequential is the discovery route ``an individual within the group'', which can occur only when $n \ge 2$: without it, the exponent falls to 0.56 and the effect with $\gamma$ estimated falls to 1.5 points, so part of the gradient is mechanical. Retaining state-generated plots raises the baseline interdiction rate but leaves the exponent and the effect almost unchanged, and the largest teams do not drive the results. Counting bystander reports as person-mediated doubles $\nu$ but, because bystander reports do not scale with team size, it also lowers $\hat\gamma$; the effect then depends strongly on whether $\gamma$ is estimated or fixed, which is why we prefer the narrow definition.

\paragraph{Sensitivity to the deadliest plots.} Casualty-weighted estimates at $\rho = 2$ ($\gamma$ estimated) change as follows. PIRUS-Plots: 9.1\% with all plots, 7.1\% without the single deadliest uninterdicted plot (1{,}048 casualties), 2.4\% without the three deadliest, and 3.6\% with casualties capped at the 99th percentile. JPED: 39.4\%, 31.9\%, 35.3\%, and 34.5\%. Counting plots equally, the estimates stay at 4.1--4.2\% and 14.1--14.6\% throughout.

\paragraph{Additional attempts.} In PIRUS-Plots, the 116 plots in which an informant or undercover agent was involved before the plot existed correspond to 10.8\% of the 1{,}071 remaining plots (9\% to 17\% by team-size class). The ``+ attempts'' column of Table~\ref{tab:combined} multiplies attempts in each team-size class by one plus this rate; for JPED, which has no comparable indicator, the U.S. rates are applied by class.

\section{Estimator Check by Simulation}
\label{app:sim}

Team sizes are drawn with replacement from the empirical PIRUS-Plots ($N = 1{,}071$) and JPED ($N = 358$) distributions, and interdiction and discovery routes from the fitted hazards; 10\% of foiled plots have unknown routes. Each scenario uses 500 replicates. The true effect is computed on the same simulated teams as the estimate.

\begin{table*}[t]
\caption{Simulation results for the effect at $\rho = 2$, in percentage points.}
\label{tab:sim}
\begin{center}\small
\begin{tabular}{llccc}
\textbf{Scenario} & \textbf{Estimator} & \textbf{True} & \textbf{Bias} & \textbf{RMSE} \\
\hline
Recovery, PIRUS-like & with routes, $\gamma$ estimated & 2.44 & $+0.00$ & 0.34 \\
Recovery, JPED-like & outcome only, $\gamma$ estimated & 6.39 & $+0.04$ & 0.75 \\
Recovery, JPED-like & outcome only, $\gamma = 1$ & 6.41 & $+0.04$ & 0.68 \\
Non-person hazard $\propto n^{0.3}$ & with routes (constant $\lambda$) & 3.62 & $-1.33$ & 1.39 \\
Non-person hazard $\propto n^{0.3}$ & outcome only & 3.62 & $-0.05$ & 0.50 \\
Team size recorded after interdiction & with routes & 2.44 & $+0.10$ & 0.37 \\
\end{tabular}
\end{center}
\end{table*}

\begin{figure*}[t]
\centering
\includegraphics[width=0.52\textwidth]{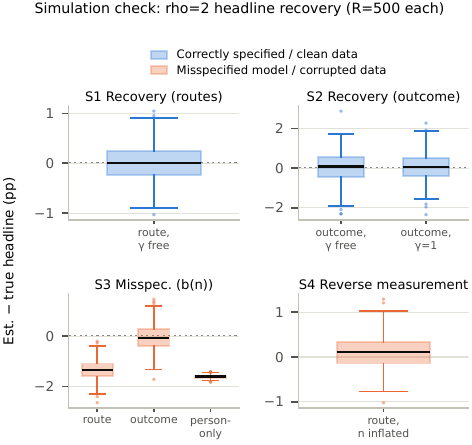}
\caption{Estimation error of the effect at $\rho = 2$ across replicates, by scenario and estimator. S1 and S2: recovery with and without routes; S3: non-person hazard $\propto n^{0.3}$; S4: team size recorded after interdiction.}
\label{fig:sim}
\end{figure*}

With discovery routes, the estimator recovers the effect without bias (Table~\ref{tab:sim}, Figure~\ref{fig:sim}). Without routes, $\hat\gamma$ is unstable and the fit reaches the $\lambda \to 0$ boundary in 22\% of replicates, as in the real JPED fit, but the effect is still recovered. Recording team size after interdiction, with one additional member for 30\% of foiled group plots, overstates the effect by 0.10 points. The two estimators respond differently when non-person detection also depends on team size. If larger plots attract more non-person detection because they have more members, removing members lowers it too; the structural estimator, which lets only the person route respond, then understates the effect by about a third, while the reduced form is nearly unbiased. If instead the dependence reflects confounding, for example more ambitious plots being both larger and more closely watched, removing members does not lower it, and the reduced form overstates. In PIRUS-Plots the two nearly coincide: the reduced-form fit gives 2.6--2.7 points, against 2.4--3.2 for the structural fit.

\section{Coding of Provider Case Reports}
\label{app:cases}

We coded every case study in the provider's threat report \citep{anthropic2026misuse}, 43 in total, strictly from the report's own statements. A case is coded as a \emph{substitution claim} if the report states or assesses that AI replaced personnel, did work that would otherwise require a team or staff, or let an individual do what previously needed a group. It is coded as a \emph{skill claim} if the report states that the actor lacked a skill that AI supplied. Table~\ref{tab:cases} gives the counts. The cases were selected by the provider as notable, and the substitution claims are the provider's assessments rather than measured headcounts. One case is an explicit counterexample of partial substitution, in which the operation still required roughly one human for every three AI personas.

\begin{table*}[t]
\caption{Coded case studies by harm area.}
\label{tab:cases}
\begin{center}\small
\begin{tabular}{lccc}
\textbf{Harm area} & \textbf{Cases} & \textbf{Substitution claim} & \textbf{Skill claim} \\
\hline
Cyber operations & 6 & 3 & 1 \\
Influence operations & 9 & 3 & 0 \\
Surveillance operations & 10 & 4 & 2 \\
Conventional weapons & 6 & 2 & 0 \\
Biological misuse & 5 & 0 & 0 \\
Scams and fraud & 1 & 0 & 0 \\
Illicit distillation & 6 & 0 & 0 \\
\hline
Total & 43 & 12 & 3 \\
\end{tabular}
\end{center}
\end{table*}

\section{Structural Scenario Study}
\label{app:scenario}

The generator draws perceived capability $B$ and actual capability $C$ from a bivariate normal distribution with correlation $\eta$. A person attempts if $B + \beta \ge \kappa$ and is capable if $C + \delta \ge \tau$, with $\kappa$ set so that 10\% attempt at baseline and $\tau$ so that a share $p_0$ is capable. All quantities are computed exactly from the bivariate normal distribution. Let $q$ denote the share who both attempt and are capable. Signs are fixed by construction, since non-negative shifts cannot reduce $q$; the informative results are magnitudes. These depend on the thin tails of the normal distribution, which is what makes a fixed shift near a rare threshold produce a large multiplier; under a heavier-tailed capability distribution the same shifts would give smaller multipliers.

\begin{figure*}[t]
\centering
\includegraphics[width=0.36\textwidth]{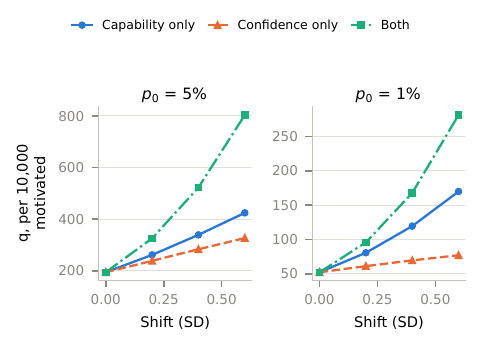}\hfill
\includegraphics[width=0.31\textwidth]{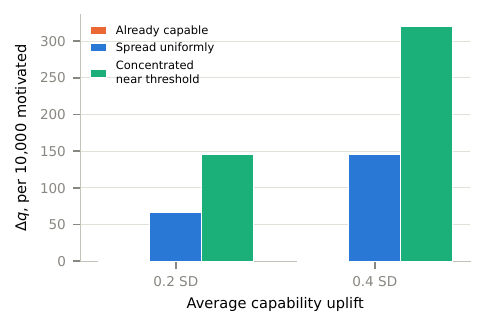}\hfill
\includegraphics[width=0.31\textwidth]{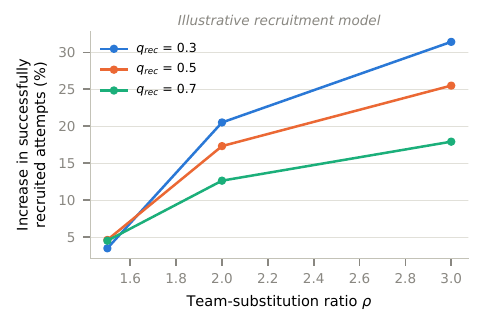}
\caption{Structural scenario study. Left: capable attempts $q$ per 10{,}000 motivated people under capability-only, confidence-only, and joint shifts ($\eta = 0.5$). Centre: the same average uplift allocated to different recipients. Right: additional attempts in the recruitment illustration.}
\label{fig:synth}
\end{figure*}

\paragraph{Confidence and capability.} With $p_0 = 5\%$ and shifts of 0.6 standard deviations, $q$ rises from 0.50\% to 1.48\% with a capability shift alone, to 1.24\% with a confidence shift alone, and to 3.67\% with both, when $\eta = 0$ (multipliers 3.0, 2.5, and 7.3). With $\eta = 0.5$, it rises from 1.94\% to 4.24\%, 3.26\%, and 8.04\% (multipliers 2.2, 1.7, and 4.1; Figure~\ref{fig:synth}, left). The people who are enabled only when both shifts occur, those initially below both thresholds, account for 31--45\% of $q$ under the joint shift across $p_0 \in \{1\%, 5\%\}$ and $\eta \in \{0, 0.5\}$.

\paragraph{Who receives the uplift.} For the same average capability uplift, directing it at people in a band just below the completion threshold raises $q$ 2.2--2.4 times as much as a uniform shift, and directing it at people who are already capable changes nothing (Figure~\ref{fig:synth}, centre).

\paragraph{Prevention offset.} With an early prevention probability of 25\% at baseline, holding expected loss constant under joint shifts of 0.6 standard deviations would require prevention to rise to 82\% ($p_0 = 5\%$, $\eta = 0.5$).

\paragraph{Recruitment illustration.} Suppose a plot requiring $n_0$ people is attempted only if the initiator recruits each of the other $n_0 - 1$, independently with probability $q_{\mathrm{rec}}$, and that with assistance it requires $\lceil n_0/\rho \rceil$. Over the empirical team sizes of PIRUS-Plots, attempts rise by 3.5\% ($q_{\mathrm{rec}} = 0.3$, $\rho = 1.5$) to 31\% ($q_{\mathrm{rec}} = 0.3$, $\rho = 3$) (Figure~\ref{fig:synth}, right). This is an illustration, not an estimate.

\section{Extensions}
\label{app:extensions}

\paragraph{A multi-stage model.} The single-stage interdiction model of Section~\ref{sec:compression} is the simplest case of a multi-state competing-risks model in which a plot advances through stages $j$ (for example planning, acquisition, possession, and attempted use), leaving stage $j$ either by advancing, with hazard $\alpha_j(u)$, or by one of several causes $k$ (interdiction by route, technical failure, resource failure, desistance), with hazards $\lambda_{k,j}(u)$. Assistance multiplies $\lambda_{k,j}$ by $1 - \zeta_{k,j}$. Team compression fixes $\zeta = 1 - (n_1/n_0)^{\gamma}$ for person-mediated interdiction and $\zeta = 0$ for the other routes, rather than leaving $\zeta$ free. With several competing exits, the probability of leaving stage $j$ by cause $k$ within duration $d$ is the cumulative incidence
\begin{equation}
\int_0^d \exp\Bigl[-\int_0^u \Bigl\{\alpha_j(v) + \sum_{k'} \lambda_{k',j}(v)\Bigr\} dv\Bigr]\, \lambda_{k,j}(u)\, du ,
\end{equation}
so suppressing one exit hazard raises the probability of surviving to meet another. A plot that escapes an informant can still be stopped later, and a full model would let that happen stage by stage. Estimating it requires records that link the timing of preparatory activities to the cause of exit for the same plots, which we leave to future work.

\paragraph{Cyber operations.} The uplift evidence is strongest for cyber operations, but no public dataset links the size of the group behind an operation to whether and how it was stopped: court records contain only operations that were caught, and provider reports are selected case studies. Calibrating the team barrier for cyber operations, where exposure runs mainly through technical traces, requires new data.

\end{document}